\documentclass[letterpaper,twocolumn,10pt]{article}
\usepackage{usenix2019_v3}
\usepackage{graphicx}
\usepackage{subfigure}
\usepackage{float}
\usepackage{amsmath}
\usepackage{booktabs}
\microtypecontext{spacing=nonfrench}
\usepackage{algorithm}
\usepackage{algorithmic}

\makeatletter
\renewcommand{\@maketitle}{%
  \newpage
  \begin{center}
    {\Large\bfseries \@title\par}
    \vspace{1em}
    {\large\itshape
      \begin{tabular}[t]{c}\@author\end{tabular}\par}
  \end{center}
  \vspace{1em}
}
\makeatother

\hypersetup{pdfauthor={Junjie Chen, Yang Li, Huijun Shen, Hongyu Wang, Xiaoqian Liu, Anqi Shen, Bang Li, Jianfeng Tan, Guo Chen}}
\title{\Large \bf Unison: SLO-Driven Bandwidth Scheduling for Elastic LLM Serving}
\author{%
  \upshape Junjie Chen\textsuperscript{1,*}\quad
  Yang Li\textsuperscript{1,*}\quad
  Huijun Shen\textsuperscript{1}\quad
  Hongyu Wang\textsuperscript{1}\quad
  Xiaoqian Liu\textsuperscript{1} \\[0.3em]
  \upshape Anqi Shen\textsuperscript{2}\quad
  Bang Li\textsuperscript{2}\quad
  Jianfeng Tan\textsuperscript{2}\quad
  Guo Chen\textsuperscript{1} \\[0.6em]
  \normalsize\itshape
  \textsuperscript{1}Hunan University \qquad
  \textsuperscript{2}Ant Group
}
\date{}

\newcommand{\runhead}[1]{\par\noindent\textbf{#1}\enspace\ignorespaces}

\begin{document}

\maketitle
\pagestyle{plain}
\begingroup
  \renewcommand\thefootnote{\fnsymbol{footnote}}%
  \footnotetext[1]{Equal contribution.}%
\endgroup

\begin{abstract}
Model-as-a-Service (MaaS) platforms serve large language models(LLMs) on shared GPU clusters under two service-level objectives (SLOs): time to first token (TTFT) and time per output token (TPOT). Production clusters link GPUs with a fast compute network but reach storage over a much slower one. Since inference leaves much of the compute network idle, recent systems also use it to transfer model weights. This traffic competes with inference for the same links. Inference traffic sustains the service rate of existing instances, while weight transfers expand serving capacity. Yet existing systems give inference strict priority, delaying capacity expansion and degrading overall SLO attainment.

We present Unison, an SLO-aware network scheduler for scaling that dynamically reallocates bandwidth to maximize joint TTFT and TPOT attainment. Based on real-time system state, Unison estimates how each candidate bandwidth share affects ongoing service and when the new replica can become ready to accept requests. It updates the scaling bandwidth share online according to the predicted net increase in requests that meet both SLOs, and it reclaims bandwidth within milliseconds by bounding the number of in-flight RDMA bytes.
We implement Unison on ModelExpress and evaluate it on four real-world
burst traces. Compared with strict inference priority, Unison achieves
up to $1.58\times$ the joint SLO attainment in colocated serving and
up to $1.59\times$ in prefill--decode disaggregated serving. Unison also
outperforms state-of-the-art baselines, improving joint SLO attainment
by $1.33\times$ and $1.17\times$
in the two deployments, respectively.

\end{abstract}

\section{Introduction}
\label{sec:introduction}
Model-as-a-Service (MaaS) platforms\cite{sand,scale,bedrock,rayserve,alibabacloud,deepinfra} serve large language models on shared GPU clusters and scale capacity on demand for diverse applications, relying on elastic autoscaling~\cite{serverlessllm,aiturbo,blitzscale,faascale,torpor} to handle bursty real-world traffic~\cite{maaswild,burstgpt,shepherd,alpaserve}.
Across diverse workloads ranging from streaming chat to multi-turn tool-using agents~\cite{maaswild,jitserve,language,survey1,survey2,survey3,evaluation}, these platforms must satisfy stringent service-level objectives (SLOs) in two dimensions~\cite{distserve}: TTFT, which determines how fast the system begins responding to a request, and TPOT, which governs the smoothness of ongoing token generation.

The HBM capacity and compute resources of a single node cannot meet the growing memory and compute demands of LLMs.
Individual serving instances therefore span multiple nodes using a range of parallelization strategies and exchange intermediate results through collective communication~\cite{tent, scale, deepspeed,loongserve}. And prefill--decode disaggregation introduces additional inter-node KV cache transfers~\cite{distserve}.
To prevent cross-node inference communication from becoming a performance bottleneck, production MaaS clusters use high-speed RDMA compute networks to carry collective communication and other inference traffic between nodes.
The compute networks typically provide hundreds of Gbps per GPU, while servers access persistent storage server through separate, lower-bandwidth storage networks~\cite{dualpath,blitzscale,gpuweaver}.

Although collective communication is latency-sensitive\cite{libra,beam,orca,nexus}, it occurs in sub-millisecond bursts between computation phases rather than continuously saturating compute links~\cite{dualpath}, leaving substantial compute-fabric capacity idle even at peak sustainable request rates~\cite{blitzscale}.
Coupled with the limited per-GPU bandwidth of storage networks, this spare capacity has led recent academic and production systems to shift traffic traditionally handled by the storage fabric onto the compute fabric.
When launching new instances, BlitzScale~\cite{blitzscale}, FaaScale~\cite{faascale}, R-Fork~\cite{r-fork} and NVIDIA ModelExpress~\cite{modelexpress} stream multi-gigabyte model weights from existing instances or host caches over RDMA compute links instead of loading them solely from storage~\cite{serverlessllm}.

Sharing RDMA NICs and switch links between inference traffic and model weight transfers causes bandwidth contention~\cite{gpuweaver,mfs}, creating a tension between sustaining existing serving capacity and bringing new capacity online.
Inference traffic sustains the service rate of existing instances, keeping ongoing requests responsive while freeing slots to admit queued ones; weight transfers determine how fast new capacity comes online to absorb surging demand.
Both traffic classes thus jointly govern end-to-end serving quality, and the right balance between them shifts as the burst unfolds.
Yet existing systems do not schedule shared bandwidth toward this end-to-end objective.
Instead, they equate serving quality with insulating ongoing inference, treating weight transfers as one-sided interference to be suppressed.
Priority-based schemes assign inference traffic strict priority or nearly all link weight, leaving only residual bandwidth for weight transfers~\cite{hydraserve,aiturbo,dualpath}.

This objective mismatch backfires precisely when elasticity matters most.
By protecting inference traffic regardless of whether ongoing requests need the bandwidth, strict inference priority (SP) starves weight transfers at the moment new capacity is most urgently needed, turning a transient burst into prolonged queueing.
On four BurstGPT burst traces~\cite{burstgpt}, weight transfers under SP receive only the bandwidth left idle by inference and take roughly $3\times$ as long as on an exclusive link; meanwhile, incoming requests pile up at the router, and tail TTFT reaches nearly $70\times$ that of unqueued requests.
Nor can a fixed bandwidth share fix this.
Because burst intensity and serving load change over time, any static split faces a dilemma: too little bandwidth for weights still stalls scaling and violates TTFT, while too much slows existing replicas and violates TPOT.
A sweep over fixed shares confirms that no single share lets every request across all four traces meet both its TTFT and TPOT targets.

These violations stem not from insufficient link capacity but from SLO-blind allocation.
An offline oracle with advance knowledge of each trace, sharing the same links, more than halves average replica readiness time and cuts cumulative queueing time by over one-third relative to SP, with zero TPOT violations.
The gap shows that bandwidth during scaling should be allocated according to how quickly existing replicas can drain the backlog, when the new replica becomes ready, and which requests the added capacity can serve in time.

We first identify a previously overlooked mismatch between the focus of existing bandwidth policies on protecting ongoing inference and the goal of maximizing end-to-end SLO attainment across all requests.
Based on this observation, we present Unison, an SLO-aware network scheduler for model scaling in MaaS platforms where online inference and weight transfers share the compute network.
Achieving this online is challenging: as load shifts and weight transfers progress, Unison must predict how each candidate bandwidth plan affects inference speed, slot release times, and replica readiness.
It must then promptly enforce the plan expected to allow the most requests to meet both TTFT and TPOT targets.
These challenges motivate three design goals. \textbf{G1} is to estimate inference and weight-transfer
rates as load changes, forecast request arrivals, and estimate remaining
output lengths. \textbf{G2} is to assess how different bandwidth plans
affect end-to-end joint SLO attainment across all requests during
scaling. \textbf{G3} is to adjust bandwidth as serving state and
transfer progress change, and to apply each new allocation promptly.

Unison achieves these goals through three components.
The \textbf{Workload and Performance Analyzer} combines runtime snapshots
with offline profiles to estimate inference and weight-transfer rates
at different bandwidth shares. It forecasts arrivals before the new
replica is ready and refines remaining output-length estimates as
decoding progresses~\cite{jitserve}. 
The \textbf{Joint SLO Attainment
Maximization scheduler (JSAM)} uses these estimates to simulate
constant-share and one-switch plans on a common timeline. It selects
a plan based on the predicted net increase in requests that meet both
SLOs and returns the initial share of that plan. 
The \textbf{Runtime Controller} periodically samples system
state and dynamically updates the bandwidth allocation by adjusting the
NIC rate cap on inference traffic. It bounds in-flight RDMA weight bytes
to reclaim bandwidth within milliseconds.

In summary, we make the following contributions:
\begin{itemize}
  \item We characterize how shared-link bandwidth allocation couples
  incumbent serving with new-replica readiness, showing that existing
  interference-avoidance policies favor active replicas, delaying
  scaling and lowering joint SLO attainment.

  \item We design Unison, an SLO-driven dynamic bandwidth scheduler
  that models incumbent progress and new-replica readiness on a common
  timeline, updates bandwidth shares by predicted net joint SLO gain,
  and reclaims borrowed RDMA bandwidth within milliseconds.

  \item We prototype Unison and evaluate it on four BurstGPT burst
  traces~\cite{burstgpt}, outperforming all five baselines in joint SLO
  attainment across all evaluated SLO settings under both colocated and
  prefill--decode disaggregated deployments.
\end{itemize}

\section{Background and Motivation}
\label{sec:motivation}

\begin{figure}[!t]
\setlength{\abovecaptionskip}{3pt}
	\centering
		\includegraphics[width=\columnwidth]{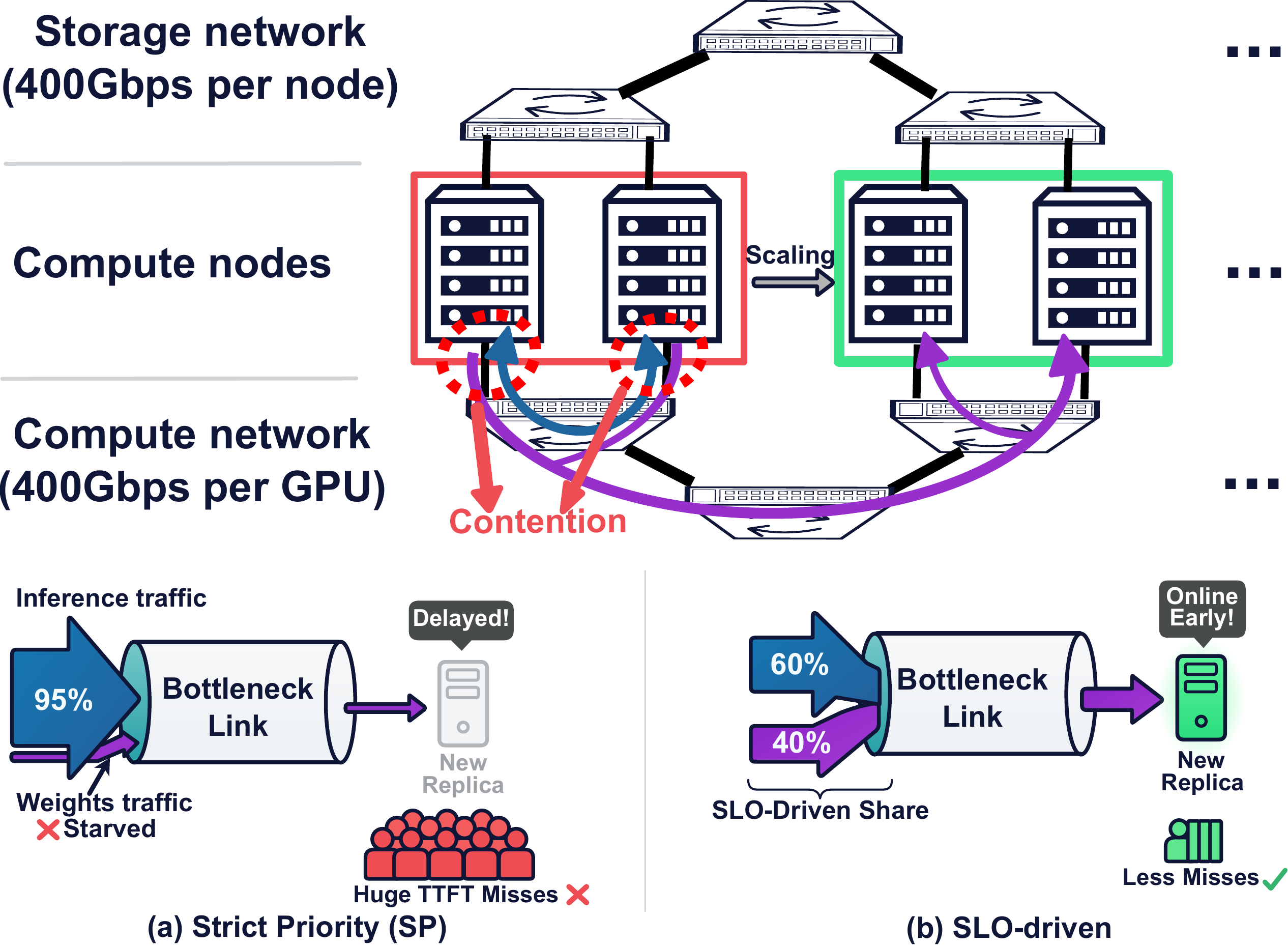}%
	\caption{Bandwidth contention between inference traffic and weights traffic on a shared compute network.}
	\label{fig:motivation}
    \vspace{-0.1in}
\end{figure}

\subsection{Compute-Fabric Sharing in MaaS}
\label{sec:motivation-sharing}

Model-as-a-Service (MaaS) platforms serve LLMs on shared GPU clusters and adjust the number of serving instances with demand. Individual instances often span multiple nodes through diverse parallelism policies and adopt prefill--decode disaggregation~\cite{distserve,splitwise,insights}. Production clusters\cite{dualpath,aiturbo} commonly deploy separate compute and storage networks (Figure~\ref{fig:motivation}). Each GPU connects via a compute NIC (C-NIC) to a high-speed RDMA compute network---for example, 400\,Gbps per GPU---that carries inter-node collective communication and  KV transfers. In contrast, all GPUs on a server typically share one or two storage NICs (S-NICs), such as 400\,Gbps or 2$\times$200\,Gbps per node\cite{dualpath}, to fetch model weights from storage servers. Because per-GPU storage bandwidth is far lower than compute bandwidth, loading hundreds of GB of weights over storage links alone severely delays new-instance readiness~\cite{blitzscale}.

Meanwhile, although inference traffic is latency-sensitive\cite{deepspeed}, it does not keep the compute network busy at all times because inference traffic occurs as brief bursts between computation phases. DualPath~\cite{dualpath} observes sub-millisecond collective bursts during inference, and BlitzScale~\cite{blitzscale} reports that substantial compute network capacity remains idle even at the highest service rate sustained by DistServe~\cite{distserve}. Recent systems~\cite{aiturbo,blitzscale,dualpath,faascale,gemini,hydraserve} therefore transfer model weights over the compute network to bypass storage network bottlenecks.

During scaling, inference traffic and model weights transfer compete for bandwidth on the shared compute network, directly tying link bandwidth allocation to the overall rate of joint SLO attainment. The bandwidth allocated to inference determines how fast prefill and decoding progress on existing instances, affecting both the latency of active requests and how quickly these instances free slots for queued requests. The bandwidth allocated to weight transfers determines when new instances become ready to serve backlogged requests and share the load from subsequent arrivals. Both queued and newly arriving requests can use slots freed by existing instances or be routed to new instances once those instances are ready. The bandwidth split therefore affects TTFT and TPOT SLO attainment across all requests. This creates a system-level trade-off. Giving more bandwidth to inference helps existing instances sustain their service rate but delays scaling. Giving more bandwidth to weight transfers brings new service capacity sooner but can slow ongoing inference. In the remainder of this section, we examine how existing systems handle this contention and quantify the potential gains from dynamic bandwidth allocation.

\subsection{Limitations of Static policies}
\label{sec:motivation-sp}

Existing schemes handle bottleneck link contention primarily through static policies represented by strict inference priority (SP, Figure~\ref{fig:motivation}(a))
Other static policies include fixed bandwidth shares (e.g., hardware ETS or fair sharing~\cite{justitia}), flow-size scheduling~\cite{pfabric,storm}, and local-deadline scheduling~\cite{d3,karuna,mfs}.
However, static policies exemplified by SP are serving-oblivious: SP leaves only residual bandwidth for weight transfers, and other static rules likewise fail to adapt jointly to active-replica execution and new-replica readiness.
Meanwhile, contention-avoidance schemes cannot avoid link sharing in prefill-decode disaggregated deployments---especially during traffic bursts when source replicas such as decode nodes continuously carry inference traffic---and therefore fall back to SP.
Consequently, as request state and transfer progress evolve, these schemes cannot dynamically determine which allocation sustains the service rate of existing replicas while expanding serving capacity in time for more requests to meet both TTFT and TPOT targets.

\begin{figure}[t]
  \centering
  \setlength{\subfigcapskip}{-8pt}
  \setlength{\subfigbottomskip}{3pt}
  \setlength{\abovecaptionskip}{5pt}

  \subfigure[TPOT of active requests]{%
    \begin{minipage}[t]{1.6in}
      \centering
      \includegraphics[width=\linewidth]{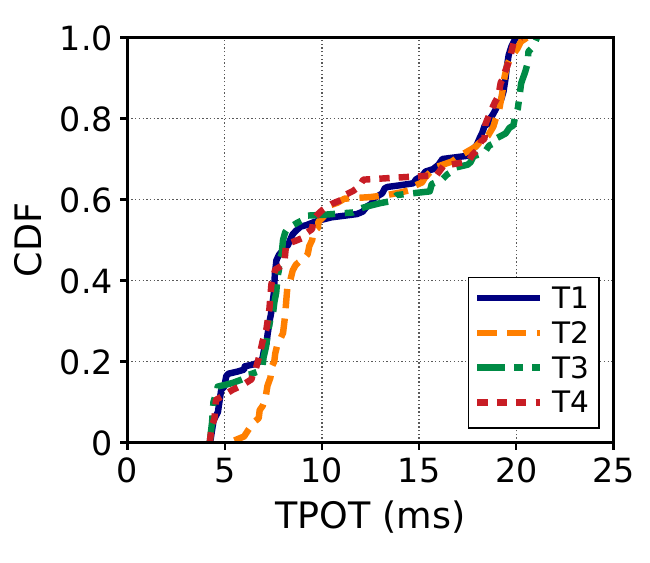}
      \label{fig:sp-tpot}
    \end{minipage}%
  }%
  \subfigure[TTFT of all requests]{%
    \begin{minipage}[t]{1.6in}
      \centering
      \includegraphics[width=\linewidth]{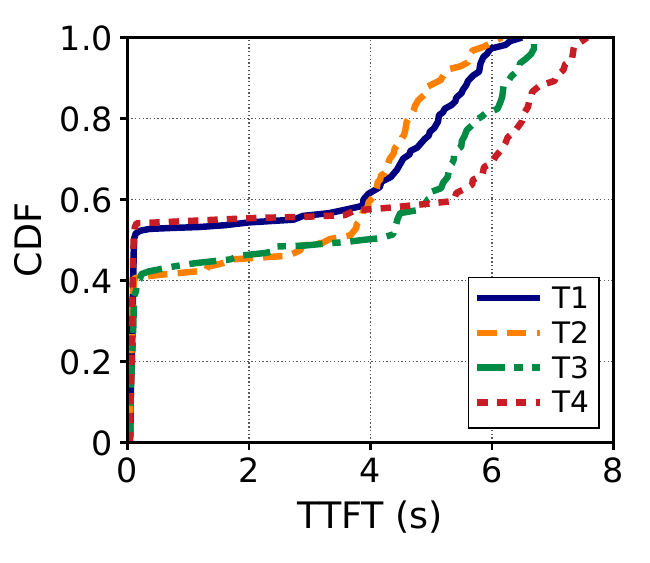}
      \label{fig:sp-ttft}
    \end{minipage}%
  }%

  \caption{Latency CDFs under strict inference priority (SP) across four
  BurstGPT burst traces over a 5\,Gbps shared compute link.}
  \label{fig:sp-cdf}
  \vspace{-0.2in}
\end{figure}

Because SP is the representative, widely adopted default policy, we quantify its impact by replaying four BurstGPT burst traces (Figure~\ref{fig:traces}) on our testbed (Figure~\ref{fig:sp-cdf}).
Under SP, protecting active inference sustains decoding and keeps TPOT tightly bounded across all bursts (Figure~\ref{fig:sp-tpot}): P90 stays near 19.85\,ms and worst-case TPOT reaches at most 20.5\,ms---only 1.1\,ms higher on the heaviest burst (T3) than T1---yielding zero TPOT misses.
However, starving weight transfers delays capacity expansion and shifts the burst penalty onto queueing, creating a sharp bimodal TTFT split (Figure~\ref{fig:sp-ttft}): while $\sim$48\% of requests finish prefill within 0.2\,s before saturation, another $\sim$45\% stall behind a multi-second plateau until the new replica loads, suffering TTFTs of 4.55--6.87\,s ($\sim$70$\times$ longer than unqueued requests). Thus, SP preserves TPOT at the expense of timely capacity expansion, incurring 60 TTFT misses across T1--T4 (Figure~\ref{fig:slo-miss}).

Other static policies fare no better: reserving a fixed bandwidth share for weight transfers via hardware ETS also misses joint SLOs across bursts (Figure~\ref{fig:slo-miss}).
Raising this static share eliminates TTFT misses by 70\%, yet throttles active decodes and triggers TPOT misses on T2 (from 60\%) and T3 (from 80\%).
More fundamentally, the zero-miss ranges of T2 (20\%--50\%) and T4 (70\%--90\%) are disjoint, confirming that no single static share avoids SLO misses across all bursts.
Motivated by these findings, we next examine how dynamic bandwidth reallocation reduces queueing and improves joint SLO attainment.

\begin{figure}[t]
  \centering
  \setlength{\subfigcapskip}{-8pt}
  \setlength{\subfigbottomskip}{3pt}
  \setlength{\abovecaptionskip}{5pt}

  \subfigure[T1]{%
    \begin{minipage}[t]{1.6in}
      \centering
      \includegraphics[width=\linewidth]{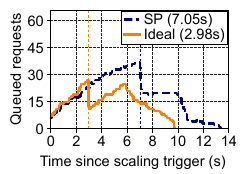}
      \label{fig:ideal-queue-t1}
    \end{minipage}%
  }%
  \subfigure[T2]{%
    \begin{minipage}[t]{1.6in}
      \centering
      \includegraphics[width=\linewidth]{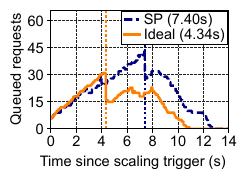}
      \label{fig:ideal-queue-t2}
    \end{minipage}%
  }%
  \\
  \subfigure[T3]{%
    \begin{minipage}[t]{1.6in}
      \centering
      \includegraphics[width=\linewidth]{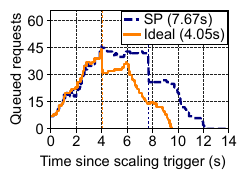}
      \label{fig:ideal-queue-t3}
    \end{minipage}%
  }%
  \subfigure[T4]{%
    \begin{minipage}[t]{1.6in}
      \centering
      \includegraphics[width=\linewidth]{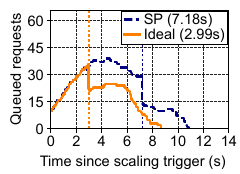}
      \label{fig:ideal-queue-t4}
    \end{minipage}%
  }%

  \caption{Router queue length after the scaling trigger under SP and
  Ideal. Legends report when the new instance becomes ready (vertical
  dashed lines).}
  \label{fig:ideal-queue}
  \vspace{-0.2in}
\end{figure}

\subsection{Dynamic Allocation: Headroom and Design Goals}
\label{sec:motivation-ideal}

To quantify the benefit of dynamic bandwidth allocation, we compare SP against an offline oracle, Ideal, across T1--T4 (Figure~\ref{fig:ideal-queue}).
With advance knowledge of each trace, Ideal dynamically reallocates compute-link bandwidth to weight transfers during scaling without violating active TPOT targets.
Until the new replica becomes ready under Ideal, the router queues of SP and Ideal differ by at most 5.5 requests, because arrivals during this phase simply exceed the capacity of the existing replica.
Once weight transfer finishes under Ideal, the two curves diverge sharply: Ideal readies the new replica in 3.59\,s on average compared with 7.33\,s under SP (2.04$\times$ faster), because weight packets under SP can use only brief idle gaps in inference traffic.
Just before the new replica becomes ready under SP, the router backlog averages 36 requests under SP versus 15 under Ideal.
Overall, Ideal cuts cumulative queueing time by 35\% relative to SP (from 1{,}120 to 729 request-seconds), drains the router queue 2.5\,s earlier on average (1.9--3.5\,s across traces), and achieves zero TTFT and TPOT misses on every trace (Figure~\ref{fig:slo-miss}).

Comparing Ideal with both static policies shows why bandwidth allocation during scaling must adapt dynamically to live workload.
SP stalls weight transfers behind inference traffic and delays replica readiness by more than 2$\times$.
Static ETS cannot match Ideal either: as shown in \S\ref{sec:motivation-sp}, no fixed share fits all four bursts, and even the best fixed share (60\%) still incurs misses on both T2 and T4 where Ideal incurs none (Figure~\ref{fig:slo-miss}).
Ideal succeeds because it knows future arrivals, remaining decode work, and how each share affects both replicas.
Realizing similar gains online without oracle knowledge defines three design goals:

\begin{figure}[t]
  \centering
  \setlength{\subfigcapskip}{-8pt}
  \setlength{\subfigbottomskip}{3pt}
  \setlength{\abovecaptionskip}{5pt}

  \subfigure[T1]{%
    \begin{minipage}[t]{1.6in}
      \centering
      \includegraphics[width=\linewidth]{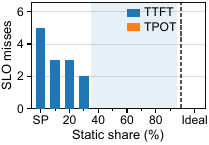}
  \label{fig:slo-miss-t1}
    \end{minipage}%
  }%
  \subfigure[T2]{%
    \begin{minipage}[t]{1.6in}
      \centering
      \includegraphics[width=\linewidth]{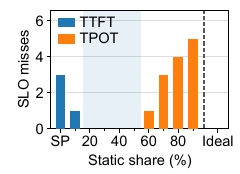}
  \label{fig:slo-miss-t2}
    \end{minipage}%
  }%
  \\
  \subfigure[T3]{%
    \begin{minipage}[t]{1.6in}
      \centering
      \includegraphics[width=\linewidth]{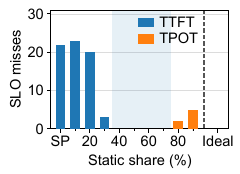}
  \label{fig:slo-miss-t3}
    \end{minipage}%
  }%
  \subfigure[T4]{%
    \begin{minipage}[t]{1.6in}
      \centering
      \includegraphics[width=\linewidth]{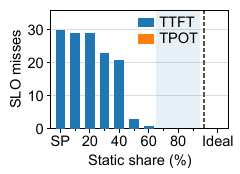}
  \label{fig:slo-miss-t4}
    \end{minipage}%
  }%

  \caption{TTFT and TPOT SLO misses across T1--T4 under SP, static ETS weight-transfer shares (10\%--90\%), and Ideal. Shaded regions denote zero-miss static shares.}
  \vspace{-0.2in}
  \label{fig:slo-miss}
\end{figure}

\noindent
\textbf{G1: Estimate service rates and workload across bandwidth shares.}
The same bandwidth share produces different prefill, decode, and weight-transfer rates as batch size and inference phase change.
Meanwhile, the remaining tokens of active requests and the arrivals before the new replica becomes ready vary with live serving state.
An online scheduler must map bandwidth shares to stage-specific service and transfer rates, estimate remaining decode work, and forecast arrivals before new-replica readiness.

\noindent
\textbf{G2: Evaluate how bandwidth plans affect joint SLO attainment across all requests.}
A queued or arriving request may either claim a slot freed by an existing replica or be routed to the new replica once it is ready.
Bandwidth allocation shifts both times and also changes request latency once execution starts.
An online scheduler must jointly simulate existing-replica service progress, weight transfer, new-replica readiness, and request routing on a common timeline, selecting the plan with the largest predicted net increase in requests meeting both TTFT and TPOT targets.

\noindent
\textbf{G3: Adjust bandwidth online and enforce each allocation promptly.}
As requests arrive and complete while remaining weight bytes shrink, an allocation that works well early in scaling can become suboptimal or slow active requests too much later.
At the link layer, capping low-priority weight traffic under strict priority cannot reclaim bandwidth from saturated inference, and in-flight RDMA bytes already queued on the NIC keep occupying the link after a share reduction or transfer completion.
An online controller must therefore reevaluate allocations as serving state and transfer progress change, enforce target shares by capping inference traffic at the sender, and bound in-flight RDMA bytes to reclaim bandwidth within milliseconds.
We realize these three goals in Unison (\S\ref{sec:design}).

\section{Design}
\label{sec:design}
\vspace{-7pt}
\subsection{Unison Overview}

\begin{figure}[!t]
  \centering
  \setlength{\abovecaptionskip}{-2pt}
  \includegraphics[width=\linewidth]{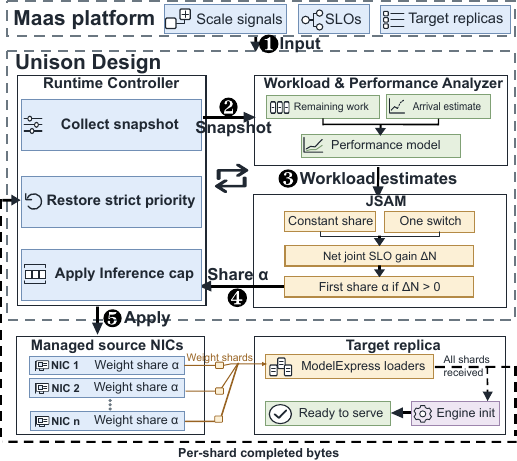}
  \caption{Unison system overview. After a scaling signal,
the Runtime Controller collects a snapshot. JSAM uses workload
estimates and the offline performance model to select a bandwidth
share $\alpha$, which the controller applies at the source NICs.
ModelExpress reports completed bytes per shard for the next decision.}
  \label{fig:overview}
\end{figure}

Figure~\ref{fig:overview} shows how Unison integrates with the serving
platform. The platform supplies the scaling signal, target replica,
request SLOs, routing policy, and runtime request state. It manages
autoscaling, transfer paths, request routing, and KV-cache transfers.
Unison runs an asynchronous control loop to select a common
weight-transfer reservation $\alpha$ across the participating source
NICs. This makes a fraction $\alpha$ of each NIC's effective egress
bandwidth available to backlogged weight transfers, which can also
use capacity left idle by inference.

The \textbf{Workload and Performance Analyzer} (\S\ref{sec:analyzer})
forecasts arrivals and estimates remaining work. The offline
performance model supplies inference and transfer rates under
different shares (\textbf{G1}). The \textbf{Joint SLO Attainment
Maximization scheduler (JSAM)} (\S\ref{sec:jsam}) compares candidate
plans on the same snapshot. It returns the best plan's initial share
if the predicted net joint SLO gain is positive and keeps the current
share otherwise (\textbf{G2}). The \textbf{Runtime Controller}
(\S\ref{sec:enforcement}) collects snapshots and dynamically updates
inference caps at the source NICs. The loader bounds in-flight RDMA
weight bytes for millisecond-scale bandwidth reclamation (\textbf{G3}).

\subsection{Workload and Performance Analyzer}
\label{sec:analyzer}

The analyzer takes the runtime snapshot from controller as inputs. It supplies JSAM with inference and weight-transfer rates at
each candidate share, estimated remaining decode work, and forecast
arrivals before new capacity is available.

\runhead{Forecasting future arrivals with a dynamic window.}
Bandwidth decisions during scaling can affect requests that have
yet to arrive. Speeding up weight transfer now can bring the new replica
online sooner and help some later arrivals meet their TTFT targets. We
therefore forecast future arrivals. Choosing how far ahead to look is a
challenge. A short window can miss requests that would still benefit
from earlier replica readiness. A long window can allow uncertain
predictions about distant arrivals to influence the current bandwidth
decision even when the weight transfer is nearly complete. 

Unison updates the forecast window using the time needed
to transfer the remaining weights under strict inference priority (SP):
\begin{equation}
H_t = \operatorname{clip}\!\left(
  \frac{W_t}{\widehat{b}_{\mathrm{SP}}},
  D_{\mathrm{TTFT}},\,2D_{\mathrm{TTFT}}
\right).
\label{eq:arrival-lookahead}
\end{equation}
Here $W_t$ is the total remaining payload across weight shards,
$\widehat{b}_{\mathrm{SP}}$ is the aggregate weight-transfer throughput under
SP, and $D_{\mathrm{TTFT}}$ is the TTFT SLO threshold. The lower
bound retains a forecast for requests that may join the backlog near
the end of the transfer. The upper bound limits extrapolation when
inference leaves little bandwidth for weights.

WarmServe~\cite{warmserve} combines recent observations with longer-term
load history and finds that a simple predictor can guide model prewarming with little overhead, although ARIMA and deep learning models may improve forecast accuracy. We use the same idea at a shorter timescale,
estimating the arrival rate from the previous 2 and 8 seconds with
weights of 0.75 and 0.25, respectively.

\runhead{Estimating remaining decode work.}
The remaining output length helps JSAM predict when an active request
will free its decode slot and how a temporary slowdown will affect its
final TPOT. Following JITServe~\cite{jitserve}, we use a quantile
regression forest (QRF)\cite{qrf} to estimate output length and update the estimate
as generation proceeds. At request arrival, the analyzer estimates a
distribution of total output lengths from the input features. When
request $r$ has generated $g$ tokens, the analyzer takes the median
among predicted lengths greater than $g$ and subtracts $g$ to obtain
the remaining length $\widehat{R}_r$. For requests still decoding,
we set $\widehat{R}_r$ to at least one token.

Let $E_r$ be the elapsed time since request $r$ emitted its first token
and $\widehat{T}_r^{\mathrm{rem}}(p)$ be its predicted remaining decode
time under bandwidth plan $p$. For an active request with $g\geq 1$,
the predicted final TPOT is
\begin{equation}
\widehat{\mathrm{TPOT}}_r(p)
  = \frac{E_r+\widehat{T}_r^{\mathrm{rem}}(p)}
         {g-1+\widehat{R}_r}.
\label{eq:tpot}
\end{equation}
The numerator combines elapsed and predicted decode time, and the
denominator counts the predicted number of output intervals after
the first token. For queued and forecast requests ($g=0$), the rollout
divides the predicted time from the first to the last token by
$\max(\widehat{R}_r-1,1)$.

\runhead{Performance model under bandwidth sharing.}
Since decode-step time and weight throughput at a given share vary with
batch size and inference phase (prefill/decode), Unison
profiles the shared path once at deployment. It determines the effective
bottleneck bandwidth $B$ via link probes or NIC cap readback, then
collects paired standalone and concurrent-transfer profiles across
representative batch sizes and input lengths, recording per-stage
timings and RDMA-completed bytes.

From these profiles, the performance model captures three coupled quantities.
First, for foreground inference, it predicts prefill time from input
length and foreground bandwidth, and captures colocated decode-step
latency from batch state (concurrency and active tokens) and foreground
bandwidth via an offline-fitted roofline\cite{roofline} form balancing a
compute-and-kernel floor against bandwidth-limited exposed
communication. Second, for weight transfer, it models throughput
separately during prefill and decode and interpolates across shares and
batch states. Third, it calibrates the new replica's service rate and
post-transfer readiness delay---covering CUDA Graph restoration and
KV-cache setup before routing.

In prefill--decode (PD) disaggregated serving, we follow BlitzScale's
direction-aware source selection~\cite{blitzscale} and use existing
decode workers as weight sources. KV-cache data from prefill workers
enters the source NICs. We therefore model contention on the source
egress between outgoing weight transfers and decode collectives.

\subsection{SLO-aware Scheduler with JSAM}
\label{sec:jsam}

During scaling, a bandwidth allocation that brings the new replica
online sooner can also delay slot releases on existing replicas.
Whether requests meet both SLOs depends on when they can start service
and how quickly they execute. To capture these effects, we use the
Joint SLO Attainment Maximization (JSAM) algorithm to simulate request
service and replica readiness on a common timeline.
At each control step, JSAM combines the runtime snapshot with the
estimates from Section~\ref{sec:analyzer} to roll out plans through
weight-transfer completion. The plans use the supported discrete shares
$\mathcal{A}$, including $\alpha=0$ for strict inference priority, and
JSAM scores them by their predicted net gain in joint SLO passes.

\runhead{Constructing constant-share and one-switch plans.}
Limiting rollouts to constant shares makes the scheduler overly
conservative. Early in a transfer, active requests often have enough
TPOT slack to tolerate higher borrowing, whereas keeping that same share
until completion would exhaust their slack and cause violations. A
constant-share rollout therefore rejects safe early acceleration that
simply needs a later reduction, and it cannot wait briefly for a nearly
finished request to free its slot before increasing the share. Searching
arbitrary multi-step schedules over the entire transfer, however, has
high overhead.

Instead, JSAM builds a small candidate set $\mathcal{P}$ with two types
of plans: constant-share plans ($p=\alpha$) that keep a single share
throughout, and one-switch plans ($p=(\alpha_1\!\to\!\alpha_2,\tau)$)
that change from an initial share $\alpha_1$ to a tail share $\alpha_2$
at offset $\tau$ from the current snapshot. To limit the search space,
JSAM considers every supported share for $\alpha_1$, while restricting
$\alpha_2$ to the top-scoring constant shares and SP. It bounds the
switch window using the incumbent batch's shortest predicted remaining
output and current decode-step time. The lower bound is the minimum
executable duration (also used when no request is decoding), and the
upper bound is the smaller of the maximum lookahead and half the
uncontended remaining transfer time. When rolling out a two-stage
candidate, JSAM simulates when a decode slot frees under $\alpha_1$
within this window to set $\tau$. Although each rollout runs through
transfer completion to account for the capacity added by the new
replica, control operates in a receding-horizon manner: the sender
applies only the selected plan's initial share
$\alpha_{\mathrm{init}}(p^\star)$, and JSAM reevaluates $\mathcal{P}$
at the next snapshot. This allows the allocation to adapt over time
while keeping the per-decision search space small.

\runhead{Simulating coupled serving and transfer timelines.}
For each candidate $p\in\mathcal{P}$, the rollout advances request
service, arrivals, and weight transfer on a single event timeline,
updating prefill, decode, and weight-transfer rates whenever the batch
state or inference phase changes. Let $\widehat{b}_p(s)$ be the
aggregate weight throughput at time $s$ under plan $p$ across the
participating sources, with completed shard transfers contributing no
further bytes. The checkpoint
transfer completes at
\begin{equation}
\widehat{t}_{\mathrm{ckpt}}(p)=\inf\!\left\{u\geq t:\int_t^u\widehat{b}_p(s)\,\mathrm{d}s\geq W_t\right\},
\label{eq:checkpoint}
\end{equation}
which the rollout computes by accumulating transferred bytes between
consecutive events. It adds the offline-calibrated readiness delay
(covering CUDA Graph restoration and KV-cache initialization) to
determine when the new replica can accept requests, and then assigns
queued and arriving requests to available replicas using the platform's
routing policy. Along this timeline, the rollout keeps the measured TTFT
and predicts final TPOT using Equation~\eqref{eq:tpot} for requests that
have already emitted a token, while simulating queueing, prefill, and
decoding for queued and forecast requests, including the KV handoff in
PD serving.

\begin{figure}[!t]
\setlength{\abovecaptionskip}{3pt}
\centering
\begingroup
\small
\setlength{\tabcolsep}{9pt}
\resizebox{\columnwidth}{!}{%
\begin{tabular}{c|c|c|c}
\hline
\textbf{Req.} & \textbf{State} & \textbf{Remaining} & \textbf{Deadline (s)} \\
\hline
R1 & Decoding & 42 units & 7.5 (TPOT) \\
R2 & Decoding & 56 units & 11 (TPOT) \\
R3 & Queued & 2 s Prefill & 7 (TTFT) \\
R4 & Queued & 3 s Prefill & 10 (TTFT) \\
\hline
\end{tabular}%
}
\par
\endgroup
\vspace{0.4em}
\includegraphics[pagebox=cropbox,width=\columnwidth]{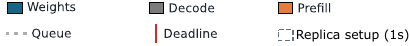}
\par\vspace{-0.4em}
\subfigure[SP]{%
\includegraphics[pagebox=cropbox,width=.48\columnwidth]{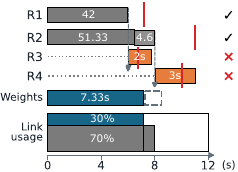}%
}\hfill
\subfigure[FS]{%
\includegraphics[pagebox=cropbox,width=.48\columnwidth]{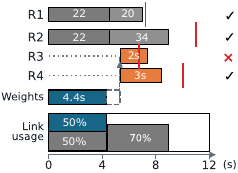}%
}\\[-1em]
\subfigure[EDF]{%
\includegraphics[pagebox=cropbox,width=.48\columnwidth]{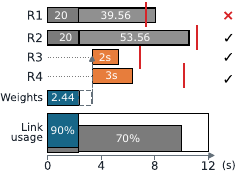}%
}\hfill
\subfigure[Karuna]{%
\includegraphics[pagebox=cropbox,width=.48\columnwidth]{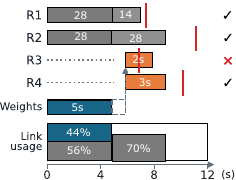}%
}\\[-1em]
\subfigure[SJF]{%
\includegraphics[pagebox=cropbox,width=.48\columnwidth]{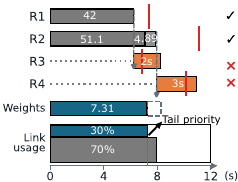}%
}\hfill
\subfigure[JSAM]{%
\includegraphics[pagebox=cropbox,width=.48\columnwidth]{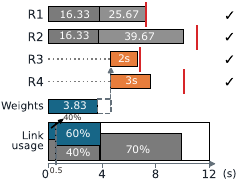}%
}
\caption{Six bandwidth scheduling policies during scaling in colocated serving. The shared
link has a capacity of 10 units/s. To account for GPU computation between collective communication, the example sets the average
inference bandwidth demand to 7 units/s (70\% of link capacity). The
checkpoint is 22 units, and EDF sets the checkpoint deadline to 4\,s to leave 1\,s for replica
setup and 2\,s for prefill before R3's TTFT deadline at 7\,s.}
\label{fig:scaleout-contention}
\end{figure}

\runhead{Compute net joint SLO gain.}
Let $D_r^{\mathrm{F}}$ and $D_r^{\mathrm{P}}$ be the TTFT and TPOT thresholds
for request $r$. The request meets its joint SLO under plan $p$ if
\begin{equation}
J_r(p)=\mathbf{1}\!\left[\begin{aligned}
\widehat{\mathrm{TTFT}}_r(p)&\leq D_r^{\mathrm{F}}\\[-2pt]
{}\land\enspace\widehat{\mathrm{TPOT}}_r(p)&\leq D_r^{\mathrm{P}}
\end{aligned}\right].
\label{eq:joint}
\end{equation}
The reference plan $p_0$ holds the applied share $\alpha_0$ constant. At
the start of scaling, $\alpha_0=0$ (SP). The net joint gain of candidate
$p$ is
\begin{equation}
\Delta N(p\mid p_0)=\sum_{r\in\mathcal{R}_t}\bigl[J_r(p)-J_r(p_0)\bigr].
\label{eq:gain}
\end{equation}
A request that newly meets both SLOs contributes $+1$, and one that no
longer meets both contributes $-1$. Because all plans are scored on the same request set $\mathcal{R}_t$,
maximizing the net gain also maximizes predicted joint SLO attainment
within the candidate set $\mathcal{P}$. Algorithm~\ref{alg:jsam} finds the
best plan in this set for the current scaling operation. It returns
$\alpha_{\mathrm{init}}(p^\star)$ for the current control period if
$\Delta N(p^\star\mid p_0)>0$ and keeps $\alpha_0$ otherwise.

Consider the example in Figure~\ref{fig:scaleout-contention}, where two requests are decoding while two queued requests await the new replica. Under SP and SJF, R3 and R4 start prefill in the slots freed by R1
and R2 on the existing replica. Both still miss their TTFT deadlines. FS and Karuna bring it online in time for R4, while R3 still
misses its TTFT deadline. Request-level EDF gives weights 90\% of the
link immediately because the checkpoint has the earliest deadline.
The new replica comes online at 3.44\,s, and R1 misses its TPOT target
after losing decode bandwidth. JSAM starts with a 40\% weight
share to let R1 make progress, then raises it to 60\% at 0.5\,s. This
allocation brings the replica online at 4.83\,s, allowing R3 to receive
its first token at 6.83\,s and R1 to finish by its 7.5\,s deadline.
Unison is the only policy in this example that meets all four
requests' SLOs.

\begin{algorithm}[!t]
\caption{Joint SLO Attainment Maximization (JSAM)}
\label{alg:jsam}
\begin{algorithmic}[1]
\REQUIRE Snapshot $S_t$, common request set $\mathcal{R}_t$, discrete shares $\mathcal{A}$, applied share $\alpha_0$
\ENSURE Target weight-transfer share for this control period
\STATE $p_0\gets$ constant plan that holds $\alpha_0$
\STATE $Y_0\gets\mathrm{Rollout}(S_t,\mathcal{R}_t,p_0)$
\STATE Roll out each constant share $\alpha\in\mathcal{A}$ and compute $\Delta N(\alpha\mid p_0)$ using Equation~\eqref{eq:gain}
\STATE Use the top-scoring constant shares and SP as second-stage shares
\STATE Combine them with initial shares and switch points $\tau$ to form $\mathcal{P}_{\mathrm{2s}}$, and set $\mathcal{P}\gets\mathcal{A}\cup\mathcal{P}_{\mathrm{2s}}$
\FOR{each two-stage plan $p\in\mathcal{P}_{\mathrm{2s}}$}
\STATE $Y_p\gets\mathrm{Rollout}(S_t,\mathcal{R}_t,p)$
\STATE Compute $\Delta N(p\mid p_0)$ from $Y_p$ and $Y_0$ using Equation~\eqref{eq:gain}
\ENDFOR
\STATE $p^\star\gets$ plan in $\mathcal{P}$ with the highest $\Delta N(p\mid p_0)$, breaking ties by lowest predicted total TTFT
\IF{$\Delta N(p^\star\mid p_0)>0$}
\RETURN $\alpha_{\mathrm{init}}(p^\star)$
\ENDIF
\RETURN $\alpha_0$
\end{algorithmic}
\end{algorithm}

\subsection{Runtime Controller}
\label{sec:enforcement}

The Runtime Controller connects JSAM to the serving platform and the
weight loader. It collects a runtime snapshot each control period and
applies the share selected by JSAM at the participating source NICs.

\runhead{Collecting runtime snapshots.}
As requests arrive and complete and weight transfer progresses, the
benefit of the current share can change. The controller collects snapshots at fixed intervals, for example
once every 10 decoding steps. Our prototype uses a sampling period
of 125\,ms. It submits the snapshot for asynchronous
scoring so that request routing and weight transfer can continue. When
JSAM returns a share, the controller updates the caps only if the
transfer is still active and the share has changed.

\runhead{Enforcing the reserved share.}
Source ranks that jointly execute the same inference batches have
similar communication demands. With comparable NIC configurations,
JSAM can keep the online search small by choosing a common
weight-transfer reservation $\alpha$ for each control period.
The controller retains hardware strict priority and, when $\alpha>0$,
caps inference traffic at $(1-\alpha)B_i$ on each managed source
NIC $i$, where $B_i$ is its effective egress bandwidth. This makes
$\alpha B_i$ available to backlogged weight traffic, which can also
use bandwidth left idle by inference. Weight payloads leave the
source NIC in the low-priority class whether the loader pushes them
or pulls them via one-sided \texttt{RDMA READ}. The controller removes the inference caps to restore strict
inference priority (SP) when $\alpha=0$, the transfer completes,
or scaling is canceled.

\runhead{Bounding outstanding weight traffic.}
RDMA operations already posted to the NIC can continue sending data
after a share change. Each loader maintains an outstanding-byte window
$W_{\mathrm{win}}$ shared across the queue pairs it manages. Let $P$ and
$C$ be the cumulative payload bytes posted and completed by that
loader. It posts the next batch of $m$ bytes only when
$P-C+m\leq W_{\mathrm{win}}$ and reclaims credits as completions arrive.
This bounds the outstanding data each loader must drain after a share
reduction or active withdrawal. We calibrate the window with 64\,KiB
work requests and choose the smallest tested window that reaches the
throughput plateau (Section~\ref{sec:components}).

\section{Implementation}
\label{sec:implementation}

We implement Unison on top of ModelExpress~\cite{modelexpress} in
approximately 4,500 lines of Python and 320 lines of C++.

\runhead{Integration and scope.}
Unison is designed to run alongside a serving platform such as NVIDIA
Dynamo\cite{dynamo}. The platform supplies the scaling signal and request state,
and Unison controls how inference and weight transfer share bandwidth
at the source NICs. The platform continues to manage transfer paths,
request routing, and autoscaling. 

\runhead{Execution backend.}
When parallel ranks span multiple nodes, the target ranks use
ModelExpress\cite{modelexpress} to pull their weight shards in parallel from matching ranks
on the source nodes via one-sided \texttt{RDMA READ}. Unison aggregates
the completed bytes across shards and applies a common bandwidth share
at the participating source NICs. After all shards arrive, Foundry~\cite{foundry}
restores the CUDA Graphs, and the new replica accepts requests once its
engine is initialized.

\runhead{Control plane.}
Python handles telemetry and asynchronous scheduling. C++ runs JSAM's
event-driven simulations and scores each plan by joint SLO attainment.
The prototype obtains request state through vLLM~\cite{vllm} runtime
hooks in both colocated and PD disaggregated deployments.
The NIC actuator maps cross-node NCCL traffic to TC7 and weight read
responses to TC0. For a managed source NIC $i$, it applies the target
share $\alpha$ by setting the TC7 cap to $(1-\alpha)B_i$ via Linux DCB
\texttt{netlink} and verifies the cap by NIC readback. In PD
disaggregated serving, the managed inference traffic is the NCCL traffic
on the weight-source decode nodes.

\section{Evaluation}
\label{sec:evaluation}

\begin{figure}[!t]
  \centering
  \setlength{\subfigcapskip}{-8pt}
  \setlength{\subfigbottomskip}{3pt}
  \setlength{\abovecaptionskip}{5pt}

  \subfigure[T1]{%
    \begin{minipage}[t]{1.7in}
      \centering
      \includegraphics[width=\linewidth]{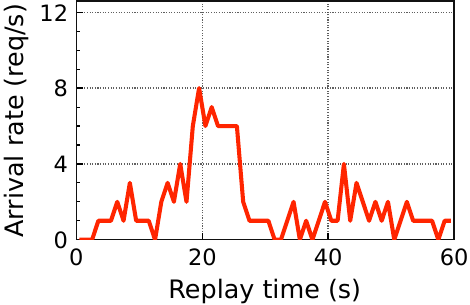}
      \label{fig:ideal-queue-t1}
    \end{minipage}%
  }%
  \subfigure[T2]{%
    \begin{minipage}[t]{1.7in}
      \centering
      \includegraphics[width=\linewidth]{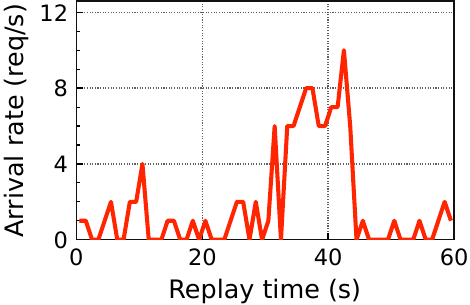}
      \label{fig:ideal-queue-t2}
    \end{minipage}%
  }%
  \\
  \subfigure[T3]{%
    \begin{minipage}[t]{1.7in}
      \centering
      \includegraphics[width=\linewidth]{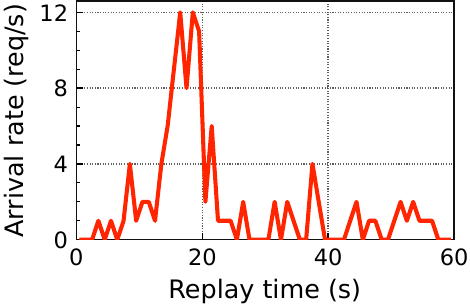}
      \label{fig:ideal-queue-t3}
    \end{minipage}%
  }%
  \subfigure[T4]{%
    \begin{minipage}[t]{1.7in}
      \centering
      \includegraphics[width=\linewidth]{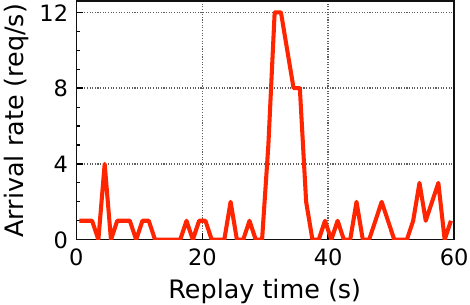}
      \label{fig:ideal-queue-t4}
    \end{minipage}%
  }%

  \caption{Arrival rates for the four BurstGPT~\cite{burstgpt} traces.}
  \label{fig:traces}
  \vspace{-0.1in}
\end{figure}

\begin{figure*}[!t]
  \centering
  \setlength{\subfigcapskip}{-6pt}
  \setlength{\subfigbottomskip}{0pt}
  \setlength{\abovecaptionskip}{3pt}
  \begin{minipage}[t]{0.488\textwidth}
    \centering
    \subfigure[TTFT of all requests]{%
      \includegraphics[width=0.485\linewidth]{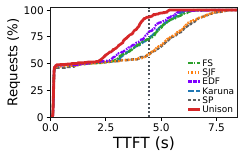}%
      \label{fig:pd-cdf-left}%
    }\hfill
    \subfigure[TPOT of all requests]{%
      \includegraphics[width=0.485\linewidth]{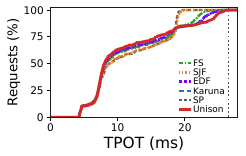}%
      \label{fig:pd-cdf-right}%
    }
    \caption{TTFT and TPOT CDFs for PD disaggregated at nominal
    SLOs with Qwen3-1.7B.}
    \label{fig:pd-cdf1}
  \end{minipage}\hfill
  \begin{minipage}[t]{0.488\textwidth}
    \centering
    \subfigure[TTFT of all requests]{%
      \includegraphics[width=0.485\linewidth]{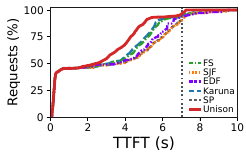}%
      \label{fig:pd-cdf2-left}%
    }\hfill
    \subfigure[TPOT of all requests]{%
      \includegraphics[width=0.485\linewidth]{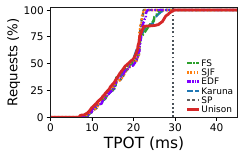}%
      \label{fig:pd-cdf2-right}%
    }
    \caption{TTFT and TPOT CDFs for PD disaggregated at nominal
    SLOs with Llama3.2-3B.}
    \label{fig:pd-cdf2}
  \end{minipage}
  \vspace{-8pt}
\end{figure*}

\begin{table*}[!t]
  \centering\small
  \renewcommand{\arraystretch}{0.92}
  \setlength{\tabcolsep}{3pt}
  \setlength{\abovecaptionskip}{3pt}
  \begin{minipage}[t]{0.488\textwidth}
    \centering
    \begin{tabular*}{\linewidth}{@{\extracolsep{\fill}}lccc@{}}
      \toprule
      Policy & \shortstack{Joint SLO\\attainment} & \shortstack{TTFT / TPOT\\attainment} & \shortstack{TTFT / TPOT\\P95 (s / ms)}\\
      \midrule
      \textbf{Unison} & \textbf{93.49\%} & \textbf{93.49\%} / 100.00\% & \textbf{4.40} / 24.58\\
      EDF & 80.02\% & 80.02\% / 100.00\% & 5.02 / 23.32\\
      Karuna & 73.60\% & 73.60\% / 100.00\% & 5.35 / 23.28\\
      FS & 73.15\% & 73.15\% / 100.00\% & 5.43 / 22.13\\
      SP & 58.85\% & 58.85\% / 100.00\% & 6.73 / 18.85\\
      SJF & 58.66\% & 58.66\% / 100.00\% & 6.70 / 19.06\\
      \bottomrule
    \end{tabular*}
    \caption{PD disaggregated at nominal SLOs with Qwen3-1.7B.}
    \label{tab:pd}
  \end{minipage}\hfill
  \begin{minipage}[t]{0.488\textwidth}
    \centering
    \begin{tabular*}{\linewidth}{@{\extracolsep{\fill}}lccc@{}}
      \toprule
      Policy & \shortstack{Joint SLO\\attainment} & \shortstack{TTFT / TPOT\\attainment} & \shortstack{TTFT / TPOT\\P95 (s / ms)}\\
      \midrule
      \textbf{Unison} & \textbf{93.70\%} & \textbf{94.15\%} / 98.55\% & \textbf{5.79} / 26.89 \\
      Karuna & 93.18\% & 93.18\% / 100.00\% & 6.59 / 24.88 \\
      FS     & 93.04\% & 93.04\% / 100.00\% & 6.41 / 25.31 \\
      EDF    & 90.72\% & 90.72\% / 100.00\% & 7.01 / 23.38 \\
      SP     & 84.22\% & 84.22\% / 100.00\% & 7.35 / 21.85 \\
      SJF    & 84.22\% & 84.22\% / 100.00\% & 7.35 / 21.85 \\
      \bottomrule
    \end{tabular*}
    \caption{PD disaggregated at nominal SLOs with Llama3.2-3B.}
    \label{tab:pd1}
  \end{minipage}
  \vspace{-8pt}
\end{table*}

\runhead{Testbed and model.}
We evaluate Unison on six identical GPU servers. Each has an 8\,GiB
NVIDIA Quadro RTX 4000 GPU, an Intel Xeon E5-2620 v3 CPU, and a
200\,Gbps NVIDIA ConnectX-6 Dx RoCEv2 NIC. All servers run Linux kernel
5.15, vLLM 0.19.1, and NCCL 2.27.5 (CUDA 12.9). PD disaggregated
serving uses NIXL 0.9.0. We use Qwen3-1.7B\cite{qwen3-1.7b} and Llama-3.2-3B-Instruct\cite{llama}, which fits within the
8\,GiB per-GPU memory budget.

The testbed's 200\,Gbps NICs provide high bandwidth relative to the
compute capacity of its GPUs. Moreover, the checkpoints (e.g., 3.4\,GB
for Qwen3-1.7B) would transfer in roughly 70\,ms at the aggregate line
rate of two source NICs. To observe
sustained contention between weight transfer and ongoing inference
during scaling, we shape switch egress to 5\,Gbps per source node for Qwen and 10\,Gbps for Llama.
At this rate, the two traffic classes share the bottleneck for several
seconds. Figure~\ref{fig:link-bandwidth-sensitivity} evaluates sensitivity to
this bottleneck rate.

In colocated serving, both the incumbent and new replicas use TP=2
across two servers. In PD disaggregated serving, the prefill
replica, incumbent decode replica, and new decode replica each use
cross-node TP=2 across the six servers. Following BlitzScale's
source-selection approach~\cite{blitzscale}, we pull weights from the
incumbent decode replica, leaving the prefill nodes' egress paths
available for KV transfers.

\runhead{Workloads and scaling trigger.}
We select four contiguous windows from the BurstGPT production
trace~\cite{burstgpt}.Since
the traces is collected from clusters with different serving capability, we follow the standard approach\cite{upscaler} to scale
the traces to fit our testbed(Figure~\ref{fig:traces}). 

Following queue-based autoscaling practice~\cite{aws-inference-autoscaling},
the platform triggers scaling when at least four requests remain
queued for 0.5\,s. It monitors the ingress queue in colocated serving
and the prefill or decode queue in PD serving.

\runhead{SLOs and baselines.}
Following HydraServe~\cite{hydraserve}, we set nominal SLOs using warm
reference batches of eight concurrent requests, each with 1,024 input
tokens and 256 output tokens. The nominal TTFT and TPOT thresholds are
5$\times$ and 2$\times$ their respective reference latencies. A request passes if it meets both thresholds. 

We compare Unison with five baselines.

\begin{itemize}
\setlength{\itemsep}{0pt}
\setlength{\parsep}{0pt}

\item \textbf{SP (Strict Priority).} Inference has strict priority, and
weight transfer uses the bandwidth that inference leaves idle ($\alpha=0$).

\item \textbf{FS (Fair Sharing).} Weight transfer receives a fixed 50\%
share during transfer.

\item \textbf{SJF (Shortest Job First).} SJF compares the equivalent
communication bytes of the incumbent's current decode step with the
remaining checkpoint bytes and prioritizes the smaller job.

\item \textbf{EDF (Earliest Deadline First).} EDF compares the earliest
deadline among in-service requests with the scaling deadline. It sets
the scaling deadline to the head-of-queue request's TTFT deadline minus
the predicted time for the new replica to produce its first token.

\item \textbf{Karuna.} This endpoint heuristic follows Karuna's
minimum-impact rule~\cite{karuna}. It estimates the minimum inference
rate from the current phase's equivalent communication bytes and the
time available for communication, then assigns the remaining bandwidth
to weight transfer.

\end{itemize}

For each SLO setting, Unison, EDF, and Karuna use the corresponding
thresholds to make online decisions. SP, FS, and SJF make the same
decisions regardless of the thresholds, so we score their execution
traces at each setting.

\subsection{End-to-End Performance}
\label{sec:overall}

\runhead{PD disaggregated serving.}
As PD disaggregation is the dominant deployment approach, we focus our evaluation on this setting. 
At nominal SLOs, Unison achieves 93.49\% joint attainment with Qwen.
This is 34.64 percentage points above SP and 13.47 points above
EDF, the strongest baseline (Table~\ref{tab:pd}). All six policies
meet the TPOT target for every request, so the gain comes from
higher TTFT attainment. Relative to SP, Unison lowers mean TTFT P95
from 6.73 to 4.40\,s. 

The Llama scenario illustrates the scheduler's joint objective.
Unison performs similarly to the baselines in joint attainment.
Compared with SP, its TTFT attainment rises from 84.22\% to 94.15\%.
Its TPOT attainment falls from 100.00\% to 98.55\% in this scenario
(Table~\ref{tab:pd1}) while joint attainment rises from 84.22\% to
93.70\%. The results shows Unison can accept
a drop in TPOT attainment when it predicts that more requests
will meet both SLOs. 

Figures~\ref{fig:pd-cdf1} and~\ref{fig:pd-cdf2} show the TTFT
and TPOT CDFs for Qwen and Llama. For Qwen, Unison reduces
mean TTFT to $0.64\times$ that of SP across the four traces. Its
TTFT CDF separates from EDF above the median, where requests
that wait during the burst account for much of the difference.
Median TPOT is similar across policies, and all requests meet
the TPOT target. This brings Unison's joint attainment to
$1.17\times$ that of EDF (Table~\ref{tab:pd}).

For Llama, Unison reduces TTFT P75 to $0.71\times$ that of SP and
$0.84\times$ that of Karuna (Figure~\ref{fig:pd-cdf2}). The gain
extends across the middle of the TTFT distribution. Many requests
receive their first token sooner even when they already meet the
target. The TPOT curves remain close through P75. The gap widens
in the upper tail, consistent with slower decoding for some
requests on the source replica during weight transfer.

\runhead{Colocated serving.}
We also evaluate Unison with Qwen3-1.7B in colocated serving.
At nominal SLOs, Unison meets both targets for every request,
compared with 85.42\% joint attainment under SP
(Figure~\ref{fig:mixed-cdf}). When the thresholds tighten to
$0.7\times$, Unison achieves 77.76\% joint attainment, ahead of
all five baselines (Table~\ref{tab:colocated}). Compared with
SP, Unison lowers mean per-trace TTFT P95 from 6.35 to 4.01\,s.

\begin{table}[htbp]
  \centering\small
  \renewcommand{\arraystretch}{0.92}
  \setlength{\tabcolsep}{3pt}
  \setlength{\abovecaptionskip}{3pt}
  \begin{tabular*}{\columnwidth}{@{\extracolsep{\fill}}lccc@{}}
    \toprule
    Policy & \shortstack{Joint SLO\\attainment} & \shortstack{TTFT / TPOT\\attainment} & \shortstack{TTFT / TPOT\\P95 (s / ms)}\\
    \midrule
    \textbf{Unison} & \textbf{77.76\%} & \textbf{93.35\%} / 84.41\% & \textbf{4.01} / 26.28\\
    FS & 58.37\% & 74.85\% / 83.52\% & 4.87 / 23.34\\
    EDF & 57.77\% & 74.02\% / 83.54\% & 4.86 / 23.37\\
    SJF & 49.33\% & 58.36\% / 88.12\% & 6.38 / 19.90\\
    SP & 49.22\% & 57.92\% / 88.22\% & 6.35 / 19.94\\
    Karuna & 47.93\% & 58.57\% / 86.28\% & 6.34 / 19.97\\
    \bottomrule
  \end{tabular*}
  \caption{Colocated at 0.7$\times$ nominal SLOs with Qwen3-1.7B.}
  \label{tab:colocated}
  \vspace{-8pt}
\end{table}

\begin{figure}[!t]
  \centering
  \setlength{\subfigcapskip}{-6pt}
  \setlength{\subfigbottomskip}{0pt}
  \setlength{\abovecaptionskip}{3pt}
  \subfigure[TTFT of all requests]{%
    \includegraphics[width=0.485\columnwidth]{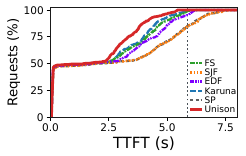}%
    \label{fig:mixed-cdf-left}%
  }\hfill
  \subfigure[TPOT of all requests]{%
    \includegraphics[width=0.485\columnwidth]{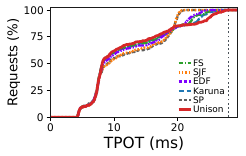}%
    \label{fig:mixed-cdf-right}%
  }
  \caption{Colocated TTFT and TPOT CDFs at nominal SLOs with Qwen3-1.7B.}
  \label{fig:mixed-cdf}
  \vspace{-8pt}
\end{figure}

\begin{figure}[!t]
  \centering
  \setlength{\abovecaptionskip}{3pt}
  \includegraphics[width=0.95\columnwidth]{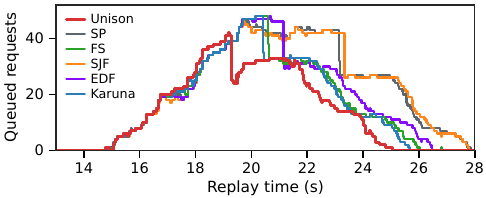}
  \vspace{-0.1in}
  \caption{Ingress queue length during colocated T3 scaling at
  nominal SLOs.}
  \label{fig:timeline}
  \vspace{-8pt}
\end{figure}

\begin{figure}[!t]
\centering
\setlength{\subfigcapskip}{-8pt}
\setlength{\subfigbottomskip}{3pt}
\setlength{\abovecaptionskip}{5pt}

\subfigure[T1]{%
\begin{minipage}[t]{1.65in}
\centering
\includegraphics[width=\linewidth]{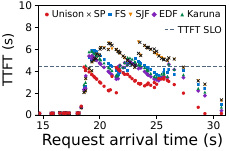}
\label{fig:request-arrive-t1}
\end{minipage}%
}%
\subfigure[T2]{%
\begin{minipage}[t]{1.65in}
\centering
\includegraphics[width=\linewidth]{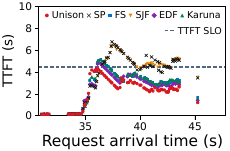}
\label{fig:request-arrive-t2}
\end{minipage}%
}%
\
\subfigure[T3]{%
\begin{minipage}[t]{1.65in}
\centering
\includegraphics[width=\linewidth]{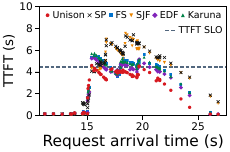}
\label{fig:request-arrive-t3}
\end{minipage}%
}%
\subfigure[T4]{%
\begin{minipage}[t]{1.65in}
\centering
\includegraphics[width=\linewidth]{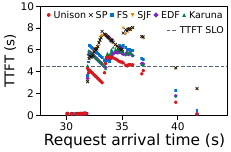}
\label{fig:request-arrive-t4}
\end{minipage}%
}%

\caption{Per-request TTFT by arrival time around Qwen scaling
in PD disaggregated across traces T1--T4.}
\label{fig:request-arrive}
\vspace{-0.1in}
\end{figure}

\runhead{Detailed performance analysis.}
Figure~\ref{fig:timeline} shows the ingress queue during
colocated Qwen scaling at nominal SLOs. Unison allocates some
bandwidth to weight transfer, so the existing replica admits
requests more slowly. When the new replica becomes ready under
Unison at 19.27\,s, about 41 requests are queued, compared with
39 under SP.

The additional capacity reverses this trend. By 19.50\,s, the
new replica has admitted 16 requests and the queue has fallen
to 26. SP is still transferring weights at this point. Over the
full replay, cumulative ingress queueing time is $0.64\times$
that of SP. 

Figure~\ref{fig:request-arrive} shows PD disaggregated serving with Qwen benefits from the shorter queue. Before the burst, TTFT is similar across
policies. The gap opens for requests arriving around scaling,
when arrivals outpace admission at the existing replica.
Unison starts serving the backlog while SP is still transferring
weights. As a result, some requests that arrived before replica
readiness receive their first token sooner. Once the queue
drains, TTFT converges across policies.

\begin{figure}[!t]
  \centering
  \setlength{\subfigcapskip}{-4pt}
  \setlength{\subfigbottomskip}{0pt}
  \setlength{\abovecaptionskip}{4pt}
  \subfigure[Qwen3-1.7B\hspace*{-16pt}]{%
    \includegraphics[width=0.488\columnwidth]{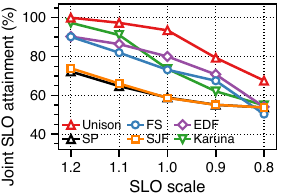}%
  }\hfill
  \subfigure[Llama3.2-3B\hspace*{-16pt}]{%
    \includegraphics[width=0.488\columnwidth]{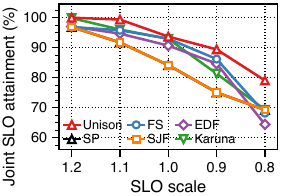}%
  }
  \caption{PD disaggregated joint SLO attainment across
  SLO scales.}
  \label{fig:slo}
  \vspace{-8pt}
\end{figure}

\runhead{Sensitivity analysis.}
\emph{SLO thresholds.}
We scale the TTFT and TPOT thresholds together in PD
disaggregated serving. Unison leads all five baselines across
the tested $0.8\times$--$1.2\times$ range in both Qwen and Llama (Figure~\ref{fig:slo}). It shows Unison can automatically adapt to varying SLO thresholds and pick the best bandwidth allocation for maximizing joint SLO attainment.

\begin{figure}[!t]
  \centering
  \setlength{\abovecaptionskip}{3pt}
  \includegraphics[width=0.92\columnwidth]{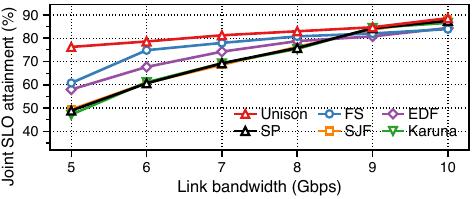}
  \vspace{-0.1in}
  \caption{Joint SLO attainment at shared link bandwidth from 5 to 10\,Gbps.}
  \label{fig:link-bandwidth-sensitivity}
  \vspace{-8pt}
\end{figure}

\emph{Link bandwidth.}
\emph{Link bandwidth.}
We sweep the shared-link bandwidth from 5 to 10,Gbps across four colocated traces at \(0.7\times\) nominal SLOs with Qwen. Unison achieves the highest joint SLO attainment at every tested bandwidth (Figure~\ref{fig:link-bandwidth-sensitivity}). Its advantage over the best baseline narrows from approximately 15.5 percentage points at 5,Gbps to 0.5 points at 10,Gbps. As link capacity increases, weight transfers can use more residual bandwidth even under strict inference priority. The new replica therefore comes online sooner under SP. 

\subsection{Component Evaluation and Microbenchmarks}
\label{sec:components}

\begin{figure}[!t]
  \centering
  \setlength{\subfigcapskip}{-5pt}
  \setlength{\subfigbottomskip}{3pt}
  \setlength{\abovecaptionskip}{5pt}

  \subfigure[PD colocated]{%
    \includegraphics[width=0.49\columnwidth]{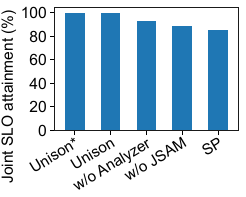}%
  }%
  \hfill
  \subfigure[PD disaggregated]{%
    \includegraphics[width=0.49\columnwidth]{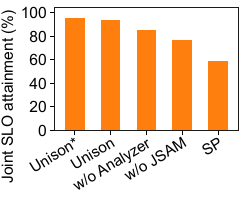}%
  }%

  \caption{Component ablations at nominal SLOs.}
  \label{fig:ablation}
  \vspace{-0.1in}
\end{figure}

\runhead{Component ablation.}
We evaluate workload prediction and joint SLO scoring in both
deployments at nominal SLOs with Qwen3-1.7B (Figure~\ref{fig:ablation}).
Unison\textsuperscript{*} uses recorded arrival times and output lengths,
both of which Unison predicts online. \emph{w/o Analyzer} retains the
performance model, considers only requests that have already arrived,
and assigns them a common default output length. \emph{w/o JSAM}
dynamically selects the largest share predicted to keep all active
decode requests within their TPOT targets, falling back to strict
inference priority if no positive share qualifies.

In colocated serving, Unison matches Unison\textsuperscript{*} at
99.78\% joint attainment, while the two ablations reach 93.14\% and 88.65\%,
respectively. In PD disaggregated serving, Unison reaches 93.49\%,
within 1.77 percentage points of Unison\textsuperscript{*} and ahead
of both ablations (85.10\% and 76.54\%). In both deployments, workload
prediction and joint scoring contribute to higher joint attainment.

\begin{figure}[t]
  \centering
  \setlength{\subfigcapskip}{-8pt}
  \setlength{\subfigbottomskip}{3pt}
  \setlength{\abovecaptionskip}{5pt}

  \subfigure[Decode TPOT]{%
    \begin{minipage}[t]{1.7in}
      \centering
      \includegraphics[width=\linewidth]{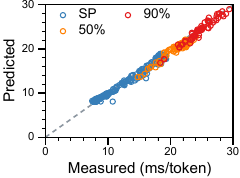}
      \label{fig:path-accuracy-left}
    \end{minipage}%
  }%
  \subfigure[Checkpoint transfer]{%
    \begin{minipage}[t]{1.63in}
      \centering
      \includegraphics[width=\linewidth]{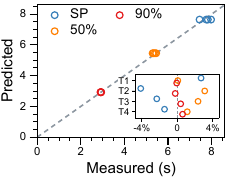}
      \label{fig:path-accuracy-right}
    \end{minipage}%
  }%

  \caption{Workload and Performance Analyzer accuracy in PD disaggregated serving.}
  \label{fig:path-accuracy}
  \vspace{-0.2in}
\end{figure}

\begin{figure}[t]
  \centering
  \setlength{\subfigcapskip}{-8pt}
  \setlength{\subfigbottomskip}{2pt}
  \setlength{\abovecaptionskip}{5pt}

  \subfigure[T1]{%
    \begin{minipage}[t]{1.7in}
      \centering
      \includegraphics[width=\linewidth]{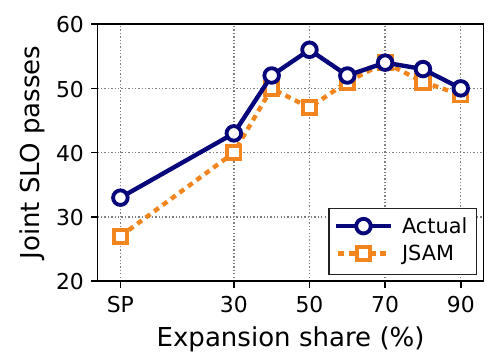}
      \label{fig:joint-SLO-passes-t1}
    \end{minipage}%
  }%
  \subfigure[T2]{%
    \begin{minipage}[t]{1.7in}
      \centering
      \includegraphics[width=\linewidth]{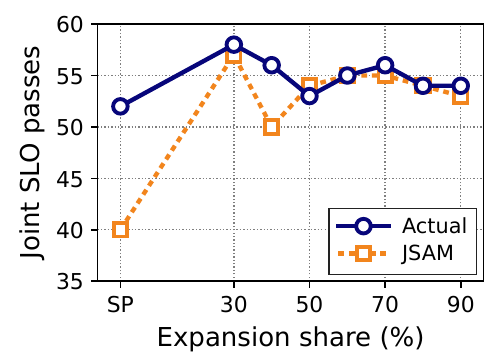}
      \label{fig:joint-SLO-passes-t2}
    \end{minipage}%
  }%
  \\
  \subfigure[T3]{%
    \begin{minipage}[t]{1.7in}
      \centering
      \includegraphics[width=\linewidth]{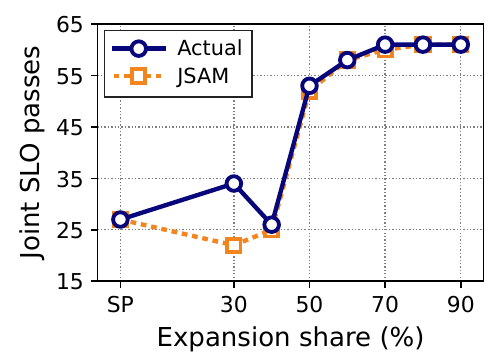}
      \label{fig:joint-SLO-passes-t3}
    \end{minipage}%
  }%
  \subfigure[T4]{%
    \begin{minipage}[t]{1.7in}
      \centering
      \includegraphics[width=\linewidth]{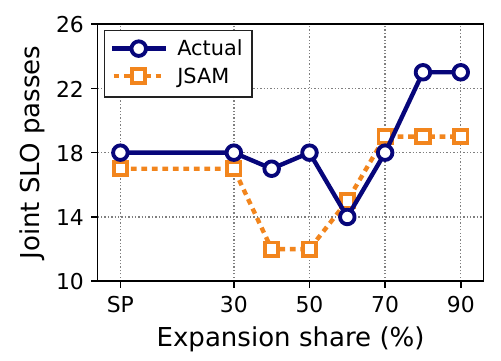}
      \label{fig:joint-SLO-passes-t4}
    \end{minipage}%
  }%

  \caption{Actual and predicted joint SLO pass counts at each fixed
  bandwidth share.}
  \label{fig:joint-SLO-passes}
  \vspace{-0.1in}
\end{figure}

\runhead{Analyzer accuracy and JSAM decision quality.}
In PD disaggregated serving, the analyzer predicts TPOT with a mean
absolute error of 0.56\,ms/token across 411 requests and weight-transfer
completion time with an error of 0.10\,s across 12 transfers
(Figure~\ref{fig:path-accuracy}). For each trace, we compare JSAM's
predicted and measured joint pass counts on the same requests at
each fixed share in $\mathcal{A}$. Predictions track the measured
trends, and the selected shares match or approach the measured optimum
(Figure~\ref{fig:joint-SLO-passes}).

\begin{figure}[!t]
\centering
\setlength{\abovecaptionskip}{3pt}
\includegraphics[width=\linewidth]{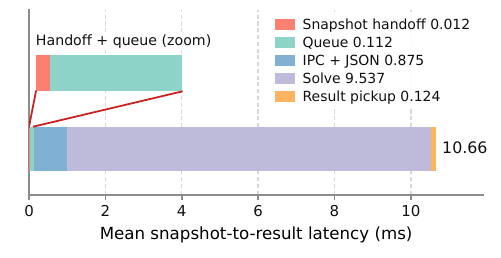}
\vspace{-0.3in}
\caption{Mean snapshot-to-result latency by stage at a 125\,ms sampling
period.}
\label{fig:breakdown}
\vspace{-8pt}
\end{figure}

\runhead{Control overhead and outstanding-byte calibration.}
Across 171 decisions, mean snapshot-to-result latency is 10.66\,ms,
or 8.5\% of the 125\,ms sampling period (Figure~\ref{fig:breakdown}).
Rollout solving accounts for 9.537\,ms (89.5\%). Pipe communication,
result pickup, queueing, and snapshot handoff take 0.875, 0.124,
0.112, and 0.012\,ms, respectively.

\begin{figure}[!t]
  \centering
  \setlength{\subfigcapskip}{-5pt}
  \setlength{\subfigbottomskip}{3pt}
  \setlength{\abovecaptionskip}{5pt}
  \subfigure[JSAM solve time]{%
    \includegraphics[width=0.49\columnwidth]{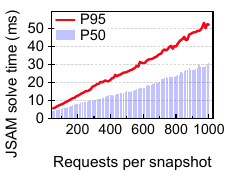}%
  }%
  \hfill
  \subfigure[Outstanding-byte window]{%
    \includegraphics[width=0.49\columnwidth]{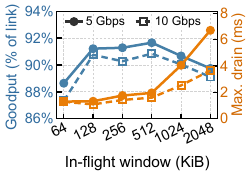}%
  }%
  \caption{Control and sender microbenchmarks. (a) Single-core JSAM
  solve time (P50 and P95) versus request count. (b) Median weight goodput and maximum CQ drain time across window sizes at 5 and 10 Gbps}
  \label{fig:control-microbenchmarks}
\end{figure}

On one logical CPU core of the weight-source server, replayed snapshots
with 50, 100, 200, 500, and 1,000 active and queued requests yield
P95 solve times of 5.71, 7.77, 12.62, 25.80, and 52.40\,ms, respectively.
P50 and P95 grow roughly linearly and stay below the 125\,ms period
(Figure~\ref{fig:control-microbenchmarks}(a)).

We sweep the outstanding-byte window $W_{\mathrm{win}}$ of the adapted
ModelExpress loader from 64\,KiB to 2\,MiB on 5 and 10\,Gbps shared
links. We use 64\,KiB work requests and perform 12 active withdrawals
per window size at each link rate. The concurrent high- and low-priority
flows are capped at 10\% and 90\% of link capacity, respectively.

At both link rates, median weight goodput levels off at 128\,KiB
(Figure~\ref{fig:control-microbenchmarks}(b)). At this window size,
goodput reaches 4.10 and 8.17\,Gbps on the 5 and 10\,Gbps links,
respectively, or about 91\% of the configured weight-transfer cap
in both cases. The maximum time from withdrawal to the final RDMA
completion is 1.33 and 1.10\,ms, respectively. Increasing the window
to 2\,MiB provides no goodput gain and increases maximum drain time
to 6.71 and 3.66\,ms. We use 128\,KiB in the end-to-end
experiments because it is the smallest window that reaches the
goodput plateau at both link rates.

\section{Discussion}
\label{sec:discussion}

\runhead{Scaling during traffic bursts.}
Unison performs best when inference traffic and weight transfers compete intensely for a shared bottleneck link. In MaaS platforms that transfer model weights over the compute fabric\cite{blitzscale,faascale}, traffic bursts raise inference load while also triggering scaling, causing weight transfers to overlap with peak serving traffic. Unison targets this high-contention scenario and improves the joint SLO attainment of the system.

\runhead{Bandwidth allocation across source ranks.}
A new replica cannot accept requests until all weight shards have arrived, so its readiness is constrained by the slowest transfer. Since source ranks typically belong to the same NCCL group and have homogeneous hardware, a unified allocation $\alpha$ keeps candidate search small and scoring fast. Under heterogeneous link capacities or imbalanced shard sizes, Unison can be easily adapted to set per-source allocations $\alpha_i$ to balance the completion time across shards.

\runhead{Limitations of the SLO objectives.}
Unison evaluates requests using a binary objective ($1$ when both TTFT and TPOT targets are satisfied, and $0$ otherwise), which suits deadline-sensitive workloads such as composite applications that interact with external services. However, this abstraction does not capture scenarios where requests are slightly late yet still offer some benefit. Supporting soft deadlines or graded scoring would better fit such cases. Importantly, Unison and JSAM operate on an abstract SLO function and can natively support such extensions.

\section{Related Work}
\label{sec:related-work}

\runhead{Request-level SLO-aware scheduling.}
Prior schedulers improve SLO attainment on existing replicas through intra-replica batching, chunked prefill, output-length-guided scheduling, and QoS-aware prioritization~\cite{fastserve,sola,multi,crossserve,goodserve,sarathi-serve,jitserve,qoserve}, as well as cross-replica request migration and locality- or transfer-aware routing~\cite{llumnix,mooncake,netkv}.
Unison addresses a complementary decision during scaling: allocating shared network bandwidth between active inference and weight transfers by jointly accounting for existing-replica service rates and how soon new serving capacity comes online.

\runhead{Instance-level disaggregation and elastic scaling.}
Elastic serving systems decouple prefill and decode or expand heavily loaded layers~\cite{distserve,splitwise,cocoscale}, while cold-start systems accelerate startup via fast checkpoint loading~\cite{serverlessllm,hydraserve}, runtime state reuse~\cite{medusa,foundry}, and peer-to-peer or multicast GPU weight transfers~\cite{modelexpress,r-fork,netloader,blitzscale,faascale}.
When borrowing network bandwidth, prior work statically avoids or strictly deprioritizes background transfers relative to compute communication via source selection, lowest-priority classes, or gap scheduling~\cite{blitzscale,aiturbo,dualpath,gemini}.
In contrast, when active inference and weight transfers contend for the same link, Unison dynamically apportions bandwidth using request backlog, remaining SLO budgets, and transfer progress---balancing active service rates against timely capacity expansion.
Our prototype integrates ModelExpress~\cite{modelexpress} for weight transfer and Foundry~\cite{foundry} for runtime state restoration, supporting both colocated and disaggregated deployments (\S\ref{sec:implementation}).

\runhead{Datacenter and RDMA traffic scheduling.}
Datacenter and RDMA frameworks schedule traffic by flow size, deadline, or queue-pair backlog~\cite{pfabric,d3,karuna,storm} and provide isolation, preemption, virtual priorities, or application-aware GPU-fabric control~\cite{justitia,perf,prioplus,gpuweaver}; in LLM serving, MFS coordinates dependent per-request stages for TTFT SLOs~\cite{mfs}.
Unlike per-flow or per-request policies, a scaling weight transfer serves many requests whose SLO feasibility depends on how soon new capacity arrives.
Unison projects active-replica progress and replica readiness on a common timeline to select the bandwidth split maximizing joint TTFT and TPOT attainment, while bounding in-flight RDMA data so bandwidth can be reclaimed on millisecond timescales.

\section{Conclusion}
\label{sec:conclusion}

We present Unison, an SLO-aware bandwidth scheduler that improves joint TTFT and TPOT attainment during LLM scaling when weight transfers share the compute network with ongoing inference. Unison builds on the observation that shared-link allocation couples existing-replica service rate with serving-capacity expansion: accelerating weight transfer brings a new replica online sooner for queued requests, whereas throttling inference traffic slows ongoing inference execution and slot release. At its core, Unison uses a readiness-aware joint SLO scheduling algorithm that evaluates how each bandwidth allocation affects ongoing inference and new-replica readiness on a shared timeline, selecting the share expected to maximize the net gain in requests meeting both targets. Furthermore, it adjusts shares online as serving state and transfer progress evolve, while bounding in-flight RDMA bytes so bandwidth can be reclaimed promptly. Our evaluation on four real-world burst traces shows that Unison improves joint SLO attainment in both colocated and prefill--decode
disaggregated serving.

\bibliographystyle{plain}
\bibliography{references}

\end{document}